\documentclass[conference,10pt]{IEEEtran}

\usepackage[T1]{fontenc}
\usepackage{cite}
\usepackage{amsmath,amssymb}
\usepackage{graphicx}
\usepackage{booktabs}
\usepackage{array}
\usepackage{xcolor}
\usepackage{url}
\usepackage[hidelinks]{hyperref}

\newcommand{\rqbox}[1]{%
  \par\smallskip\noindent\fbox{\parbox{\dimexpr\columnwidth-2\fboxsep-2\fboxrule\relax}{#1}}\par\smallskip}

\begin{document}

\title{The Lord of the Logs: Does the Choice of Logging Library Affect Energy Consumption in Python?}

\author{
\IEEEauthorblockN{Anusha Waseem}
\IEEEauthorblockA{\textit{SQM Research Lab, Computer Science}\\
\textit{University of Manitoba}\\
Winnipeg, Canada\\
waseema@myumanitoba.ca}
\and
\IEEEauthorblockN{Shaiful Chowdhury}
\IEEEauthorblockA{\textit{SQM Research Lab, Computer Science}\\
\textit{University of Manitoba}\\
Winnipeg, Canada\\
shaiful.chowdhury@umanitoba.ca}
}

\maketitle

\begin{abstract}
Computing's electricity use is growing quickly, and
small implementation choices add to it: logging runs in almost
every server, pipeline, and training loop, and its energy
accumulates over millions of calls. Yet, to our knowledge,
logging energy has so far been measured only in Android apps,
and never compared across logging libraries. We measured the
whole-system energy of seven Python logging libraries with a
hardware power meter, across six logging rates and six message
sizes in 5,290 runs, and then replaced the logging library in
Hugging Face Transformers and TensorFlow workloads. In the benchmark,
logging at 10 messages per second or less added at most
0.18\,W, whichever library was used. At 100 and 1,000 messages
per second, the libraries differed: Picologging used about half
the energy per message of the standard library and Aiologger
about eight times as much, and the logging rate generally
mattered more than the message size. These savings also carried over to real applications: when configured to emit about two million log messages per
run, the Hugging Face Transformers and TensorFlow workloads used
1,235\,J and 828\,J less energy with Picologging than the
standard library. Library choice therefore
matters for energy where logging is frequent and makes
up a noticeable share of a program's work.

\end{abstract}


\section{Introduction}
\label{sec:intro}

Computing now consumes enough electricity to matter at a
global scale. Data centres used about 485\,TWh in 2025,
and this demand is projected to roughly double by 2030,
with electricity use by AI-focused data centres expected
to triple~\cite{iea2026}. 
Large language models
consume energy both during training and throughout their
use: training GPT-3 alone was estimated to use about
1,287\,MWh~\cite{patterson2021}, and serving models
adds a continuing cost~\cite{iea2026}.
Reducing this energy is not only a hardware problem,
because software implementation choices also affect
energy consumption~\cite{oliveira2021collections}.

Software is also something developers control directly. Choosing
one Java collection implementation over another, for
example, can change an application's energy consumption
while preserving the required
functionality~\cite{oliveira2021collections}.
Small differences between implementations add up when
an operation is repeated often, and logging is such an
operation. It supports debugging and monitoring by
recording information about an application's
execution~\cite{zeng2019}, and in Python's standard
logging module, every message is turned into a record
and passed to handlers that format and write
it~\cite{pylogging}. This raises two practical questions:
does the library a developer chooses change the energy
cost of logging, and if it does, does the saving remain
noticeable once logging is only one part of a larger
application?

The energy cost of logging has received limited attention.
Chowdhury et al.~\cite{chowdhury2018} measured logging
energy in 24 Android apps in controlled experiments:
logging up to about ten messages per second had little
effect, but higher logging rates and more disk flushes
raised energy consumption. Zeng et al.~\cite{zeng2019}
found that logging significantly increased response time
and estimated battery consumption in controlled tests of
eight Android apps. Both studies measured logging as a
whole for Android apps; neither compared logging
libraries or tested whether replacing one reduces the
energy of a complete application.

We seek to give developers that evidence: when does the
choice of logging library change energy consumption,
and by how much? We study this question in Python because
of its widespread use in AI and data science~\cite{github2025},
and because Python offers several logging libraries that
are built in different ways (Section~\ref{sec:related}).
We compare seven of them in two settings: a controlled
benchmark that we developed, which varies logging rate and
message size, and machine-learning workloads built on
Hugging Face Transformers and TensorFlow. We chose
machine-learning workloads because AI drives much of the
growth in computing's electricity use, and because training
loops log their progress repeatedly~\cite{foalem2024}.
We answer two research questions:

\begin{itemize}
\item \textbf{RQ1:} Do Python logging libraries differ in energy consumption, and how do logging rate and message size affect these differences?
\item \textbf{RQ2:} Does replacing a logging library in real-world applications save the energy that the benchmark predicts?
\end{itemize}

Our results show that the logging library matters when
logging is frequent. At 10 messages per second or less,
the largest upper confidence bound on added power was
0.18\,W. At 1,000 messages per second, Picologging used
about half the incremental energy per message of the
standard library, and the most and least efficient libraries
differed by about 8.9\,mJ per message (RQ1). In workloads
configured to emit about two million messages per run,
replacing the standard library with Picologging reduced
application energy by 3.2\% in Hugging Face
Transformers and 4.3\% in TensorFlow (RQ2). Developers
should therefore examine frequent logging paths and test
the energy benefit of a replacement in their own application.

Our contributions are:
\begin{itemize}
\item a reusable benchmark for measuring logging energy
at controlled logging rates and message sizes;
\item hardware-measured evidence comparing the energy
costs of seven Python logging libraries;
\item experiments with Hugging Face Transformer and
TensorFlow testing whether replacing a logging library
delivers the energy savings predicted by the benchmark.
\end{itemize}
All code, raw power traces, and analysis scripts are
available at \url{https://github.com/SQMLab/python-logging-energy}.

\section{Background and Related Work}
\label{sec:related}

This section reviews the costs of logging
(Section~\ref{sec:related-logging}) and how software
implementation choices affect energy consumption
(Section~\ref{sec:related-energy}).

\subsection{Logging and Its Cost}
\label{sec:related-logging}

Logging records the runtime information that developers use to debug failures, monitor systems, and understand behaviour~\cite{chen2021}. It is pervasive: Yuan et al.~\cite{yuan2012} found logging code throughout four C/C++ server projects, Chen and Jiang~\cite{chen2017} found it in all 21 Java projects they studied, and Zeng et al.~\cite{zeng2019} found it in 88.6\% of 1,444 Android apps. In Python, over 99\% of the 1,166 containerized projects studied by Alves and Paula~\cite{alves2021} use the standard logging module, and machine-learning applications log mostly through such general-purpose libraries, especially during model training~\cite{foalem2024}. Logs are also a key input for monitoring and anomaly detection~\cite{he2016,he2021}.

Logging is not free. Developers weigh its benefits against its costs and balance the two with ad hoc strategies~\cite{li2021}. To limit runtime overhead, Log2 decides at runtime which messages to output under a log-volume budget~\cite{ding2015}, and Log20 places log statements under an overhead threshold~\cite{zhao2017}. These approaches target execution time, but a faster program is not always a more energy-efficient one~\cite{pereira2021}. To our knowledge, the energy of logging has only been measured on Android. Chowdhury et al.~\cite{chowdhury2018} varied logging rate and message size and found that the logging rate and the number of disk flushes significantly affected energy, while logging up to about ten messages per second had little effect. Zeng et al.~\cite{zeng2019} estimated logging's battery overhead in eight apps with Android's own battery statistics and found it significant in controlled tests, though less often under realistic usage.

The choice of logging library has consequences. Kabinna et al.~\cite{kabinna2016} found that 33 of 223 Apache Software Foundation projects migrated their logging library at least once, with performance improvement among the reasons, and that most migrating projects encountered post-migration bugs. In Python, the standard logging module passes each event through a pipeline: a logger checks the event's level, builds a record, and hands it to handlers that format and write it~\cite{pylogging}. Alternative libraries change this pipeline. Picologging is a drop-in replacement for the standard API written in compiled code~\cite{picologging}, Structlog builds structured events through a chain of processors~\cite{structlog}, and Aiologger performs non-blocking, asynchronous logging for asyncio applications~\cite{aiologger}. Although these libraries do the same work in different ways, no study has measured whether they differ in energy, or whether the effect of logging rate found on Android also holds on other machines.

\subsection{Energy Impact of Library and Design Choices}
\label{sec:related-energy}

Logging is already treated as an energy cost: the catalog of mobile energy patterns by Cruz and Abreu~\cite{cruz2019} includes \emph{Suppress Logs}, which advises developers to avoid intensive logging. This advice concerns how much an application logs, not which library it logs with. Yet the choice of implementation alone can change energy while the functionality stays the same: choosing the wrong Java collection costs up to 300\% more energy than the most efficient one~\cite{hasan2016}, replacing collections in real applications reduced their energy~\cite{oliveira2021collections}, and bundling view updates often cut an app's energy by about 30\%~\cite{chowdhury2019}. How large such a saving is, however, may depend on multiple factors: the most efficient Java collection depended on the operations performed~\cite{hasan2016}, Polars used less energy than Pandas on large dataframes but not consistently on small ones~\cite{nahrstedt2024}, and HTTP/2 saved client-side energy on high-latency networks but not at very low latency~\cite{chowdhury2016}. A saving can also shrink once the faster implementation runs inside a larger application: in full deep-learning pipelines, Polars' CPU savings during preprocessing were only marginal~\cite{kumar2026}.

Logging libraries are alternative implementations of the same functionality, yet to our knowledge no study has compared their energy. We therefore ask when the choice of logging library matters (RQ1) and whether its saving survives inside real applications (RQ2). To answer these questions, we compare seven Python libraries under the same logging rates and message sizes with a hardware power meter, and test the most efficient one in two machine-learning applications.

\section{Methodology}
\label{sec:method}

This section describes the controlled experiment (RQ1), the applications (RQ2), and how we measured and analysed energy.

\subsection{Libraries}
\label{sec:libraries}

First, we reviewed three practitioner guides to Python logging~\cite{highlight2023,betterstack2026,dash02026} and chose the five libraries that appear in all of them: the standard \texttt{logging} module (Stdlib), Loguru, Logbook, Structlog, and Picologging. After that, we added two more libraries: python-json-logger because it is widely used, with 86.5 million monthly downloads as shown in Table~\ref{tab:libraries} and Aiologger ~\cite{aiologger} because it logs asynchronously, as a coroutine in the event loop of an \texttt{asyncio} application ~\cite{pyasyncio}. Among these seven, Picologging is built differently: it reimplements the standard API as a compiled C extension rather than in Python~\cite{picologging,dash02026}, which lets us test whether compiled code lowers the energy of logging.  The seven libraries (Table~\ref{tab:libraries}) thus cover built-in, compiled, alternative-API, structured, and asynchronous designs; Stdlib serves as the baseline. 



\begin{table}[t]
\centering
\caption{Library versions and monthly PyPI downloads
(pypistats, 8 November 2026).}
\label{tab:libraries}
\small
\begin{tabular*}{\columnwidth}{@{\extracolsep{\fill}}lr@{}}
\toprule
Library (version) & Downloads \\
\midrule
Stdlib (\texttt{logging}, Python 3.10.12) & Built in \\
Picologging (0.9.3) & 13.3\,K \\
Loguru (0.7.3) & 65.9\,M \\
Logbook (1.9.2) & 3.9\,M \\
Structlog (25.5.0) & 95.2\,M \\
python-json-logger (4.0.0) & 86.5\,M \\
Aiologger (0.7.0) & 45.9\,K \\
\bottomrule
\end{tabular*}
\end{table}

\subsection{Workload Factors}
\label{sec:factors}


We use the six logging rates and six message sizes of Chowdhury et al.~\cite{chowdhury2018}: 0.01, 0.1, 1, 10, 100, and 1,000\,messages/s, and 64, 512, 1,024, 1,536, 2,048, and 8,192\,bytes; each message repeats the ASCII character \texttt{X}. Each library writes its messages to a log file on the machine's local drive rather than to the console, because writing logs to files is the usual practice in deployed software: systems record their runtime information in log files~\cite{gholamian2021}, which developers and operators later collect and analyse~\cite{he2021,nagaraj2012,syer2013}. Every logging statement has a level, and messages below the level set for the logger are discarded~\cite{li2017}; we set this threshold to DEBUG, the most verbose common level, and emit every message at DEBUG, so that all messages are processed and written.

\subsection{Benchmark Driver and Controls}
\label{sec:benchmark}


All libraries run in the same test program, the driver, and a small adapter per library only sets up that library's logger, so every library receives exactly the same workload. Before a run, the driver creates one message of the required size. It then calls the logger with this message at fixed times, for example, it makes one logging call every millisecond. After each call, the driver waits until the next call is due. Each run lasts 120 seconds, so at 1,000\,messages/s it writes 120,000 messages. 

Aiologger is asynchronous: a logging call can return before the message has been written, and the writing finishes later in the background. Following the library’s documentation, our driver waits after each call until its message has actually been written; without this wait, about 3\% of the lines were lost or corrupted in our tests. Because of this wait, Aiologger fell behind at the highest rate: at 1,000,messages/s, 34--38\% of its calls started late, because the previous message was still being written when they were due.

The driver itself also uses energy, because it wakes up for every scheduled call. To separate this cost from the cost of logging, we run two controls at every rate: NOOP, the normal driver with a logging call that does nothing, and NOOP\_ASYNC, the same for the asynchronous driver. Subtracting the matching control leaves the energy of logging alone (Section~\ref{sec:energy}).
 
Like Chowdhury et al.~\cite{chowdhury2018}, we run each workload for 120 seconds, which gives the processor time to settle its frequency and produces at least two messages at the lowest rate, 0.01\,messages/s. Running each test at least 10 times is common practice in software energy research~\cite{chowdhury2018}; we repeated every test 20 times: each of the 252 combinations of library, rate, and size (5,040 runs) and each of the two controls at each of the six rates (240 runs). With 10 runs in which the machine only stayed idle, which we recorded but do not use, the campaign comprised 5,290 runs.

\subsection{Measurement Setup}
\label{sec:setup}

All runs used one desktop machine, a Dell XPS 8930 with an Intel Core i7-9700K processor (8 cores, 3.60\,GHz), 32\,GB of RAM, and an NVMe SSD, running Ubuntu 22.04.5 (Linux 6.8) and Python 3.10.12; its GPU was idle in all runs, and its CPU frequency settings were left unchanged (\texttt{intel\_pstate} driver, \texttt{powersave} governor, turbo enabled). The machine's power cable is plugged into one output of a Quarch IEC Mains Power Analysis Module (QTL2843-03)~\cite{quarchpam}, so the module measures the power of all of the machine's components, including storage and power-supply losses. We used a hardware meter rather than a software estimator such as CodeCarbon~\cite{courty2024}, because these estimators model the CPU, GPU, and memory but not the storage drive, and writing log files to disk is part of the cost of logging.

The module measures the voltage and current 8,000 times per second. For each measurement, voltage times current gives the power at that moment, and the energy used during a period $W$ is the sum of these powers, each multiplied by the time between two measurements, $\Delta t = 125\,\mu$s:
\begin{equation}
E(W) = \sum_{k \in W} v_k\, i_k\, \Delta t,
\label{eq:window}
\end{equation}
where $v_k$ and $i_k$ are the voltage and current of measurement $k$. During every run, we also record the CPU load and temperature, the GPU's power state, and the disk activity, which we use for the stability checks and to compute the CPU time per message.


\subsection{Run Protocol}
\label{sec:protocol}


Before the campaign, we restarted the machine and closed all applications except the desktop session, system services, a terminal, and the meter's server. The operating system's background activity cannot be switched off completely, so before every run we waited until the machine was quiet: for 10 seconds, all other programs together used at most 3\% of the CPU (about a quarter of one core), the disk was idle, with almost no data from earlier runs still waiting to be saved and the CPU had cooled to within 2\,$^\circ$C of its idle temperature.

Each run then went through three phases: the 30 seconds of idle; the 120-second workload, in which the library logs and another 30 seconds of idle. The meter records throughout, and the benchmark notes when each phase starts and ends.

We ran the 5,290 runs in 20 rounds; each round ran every test once, in random order. Randomizing the order of runs is a standard principle of experimental design~\cite{wohlin2012}, and energy studies use it so that changes in the machine over time, such as day and night temperatures, affect all compared versions equally rather than only some of them~\cite{cruz2021guide,barbaroque2024}.

\subsection{From Power to Energy per Message}
\label{sec:energy}
The measured energy of each workload comprises the idle machine, the driver’s timing loop, and logging; we isolate the logging component

\textbf{Removing the idle machine.} We multiply the average power of the idle phases before and after the workload by the workload’s length and subtract the result from the workload’s energy:
\begin{equation}
E_{\text{above},i} = E_{\text{work},i} - \frac{P_{\text{pre},i} + P_{\text{post},i}}{2}\, T_i ,
\label{eq:above}
\end{equation}
where $i$ is one run, $E_{\text{work},i}$ is the energy measured
during its workload, $T_i$ is the length of the workload,
$P_{\text{pre},i}$ and $P_{\text{post},i}$ are the average powers of
the idle phases before and after it, and $E_{\text{above},i}$ is the
energy the run used above idle. We use both idle phases because idle
power can change slightly during a run.

\textbf{Removing the timing loop.} The control at the same rate runs the same timing loop but logs nothing, so its energy above idle is the cost of the loop alone. We subtract it, leaving the energy of logging, and divide by the number of messages written:
\begin{equation}
e_i = \frac{E_{\text{above},i} - \overline{E}_{\text{above}}(c, r)}{N_i},
\label{eq:perlog}
\end{equation}
where $\overline{E}_{\text{above}}(c, r)$ is the average energy
above idle of control $c$ (NOOP, or NOOP\_ASYNC for Aiologger) at
the run's logging rate $r$, $N_i$ is the number of messages the run
wrote, and $e_i$ is the run's energy per message.
On average, for example, a Stdlib run at 1,000\,messages/s used about
4,580\,J: about 4,210\,J for the idle machine, 220\,J for the timing
loop, and 150\,J for logging, which is 1.2\,mJ per message.

\subsection{Data Quality}
\label{sec:quality}


Before data collection, we defined four quality rules to
identify disturbed or incomplete runs and excluded every run
that violated at least one rule:

\begin{itemize}
    \item The machine's idle power changed by more than
    1\,W between the beginning and end of the run
    (520 runs). Such a change makes it difficult to separate
    the workload's energy from changes in the machine's
    baseline power.
    
    \item Other programs used more than 3\% of the CPU
    while the library was logging (22 runs), meaning that
    the measurement also included their work.
    
    \item The log file contained fewer records than expected
    (20 runs, 18 involving Aiologger), meaning that the
    library did not complete the same amount of work as the
    other runs.
    
    \item Disk activity substantially exceeded the size of
    the generated log file (10 runs), indicating that another
    process was also writing to the disk.
\end{itemize}

Out of 5,290 scheduled runs, 566 executed runs were excluded
for violating at least one quality rule; six violated two rules.
Two additional runs did not start because the machine failed
to become quiet, leaving 4,722 runs for analysis. The
exclusion rate was similar across libraries (8.9--12.8\%),
reducing the risk that exclusions favoured a particular
library.

\subsection{Real-World Applications}
\label{sec:apps}

To answer RQ2, we needed real applications that use a Python logging library and log repeatedly while they run. Machine-learning training meets both needs: machine-learning code logs mostly during training, through general-purpose logging libraries~\cite{foalem2024}, and writes progress messages as training proceeds. It is also where much of Python is used~\cite{github2025} and where a growing share of computing's electricity goes~\cite{iea2026}. We chose two widely used open-source frameworks whose logging is built on Stdlib, so that the most energy-efficient library from RQ1 can be swapped in directly: Hugging Face Transformer~\cite{wolf2020} and TensorFlow~\cite{abadi2016}.

We proceeded in four steps. First, we ran each application as it is, with its existing Stdlib-based logging. Second, we replaced Stdlib with the most energy-efficient library from RQ1. Third, because a training run spends far more energy on training than on logging, we also ran the applications with logging switched off. Like earlier studies~\cite{chowdhury2018,zeng2019}  that compared applications with logging enabled and disabled, we also ran each application with logging switched off, by raising its logging level, and took the energy difference between runs with and without logging. Fourth, we increased the amount of logging. In their normal configurations, both applications wrote less than one message per second, which is typical of real applications~\cite{chowdhury2018}; some developers, however, need far more, for example verbose debug messages to diagnose a failure~\cite{li2017} or detailed logs to diagnose performance problems~\cite{ding2015}. We therefore added a configuration in which the training script writes extra messages after every training step while training exactly as before: about two million messages per run in both applications (5,000 per step in Hugging Face Transformer and 6,667 in TensorFlow), beyond the highest rate of our benchmark.

All application runs used the same meter, stability check, and quality rules as the benchmark, with the conditions in random order within each round. The number of runs was fixed in advance: 30 rounds per configuration. The heavy-logging configurations compared only Stdlib and Picologging, without logging switched off. A run lasts until training finishes, and its energy is the energy of the whole run above the machine’s idle power before it.

\textbf{Hugging Face Transformer.} We fine-tuned DistilBERT ~\cite{sanh2019} for 400 training steps on the SST-2 sentiment-classification task of the GLUE benchmark~\cite{wang2018}, using \texttt{run\_glue}, the example training script that ships with Transformers 4.57.6. We chose DistilBERT because it keeps 97\% of BERT's language-understanding performance while being 40\% smaller and 60\% faster~\cite{sanh2019}, so it can be fine-tuned on a CPU like our benchmark, and SST-2 because it is a standard task of GLUE, a widely used benchmark for language models.

\textbf{TensorFlow.} We trained ResNet-18~\cite{resnet2016}, a widely used image-classification network, for 300 steps on the CIFAR-10 dataset~\cite{cifar2009}, using the TensorFlow Model Garden v2.20.0, TensorFlow's official collection of model implementations~\cite{tfmodelgarden}. 
This setup adds a second framework and a different kind of model, for images instead of text, and is a standard benchmark small enough to train on a CPU.


\subsection{Statistical Analysis}
\label{sec:stats}

The benchmark's energy measurements were often not normally
distributed according to Shapiro-Wilk test, so, like Chowdhury et
al.~\cite{chowdhury2018}, we used non-parametric tests for RQ1.

\textbf{RQ1.} To find out whether two libraries use different
amounts of energy, we compared the runs of every pair of synchronous
libraries with a two-sided Wilcoxon rank sum test. Because we compare
15 pairs, some differences could appear significant by chance alone,
so we adjusted the $p$-values with the Holm method, which keeps the
chance of any false positive across all pairs at 5\% or less. A
$p$-value shows whether two libraries differ, but not by how much, so
we also report the size of each difference as Cliff's
$\delta$~\cite{romano2006} and give each average a 95\% confidence
interval, the range within which the true value very likely lies,
computed by bootstrapping. To find out whether larger messages cost
more energy, we used Kendall's $\tau_b$ for each library, a
correlation that measures whether energy tends to rise as message
size increases. Aiologger runs in a different driver, whose own
energy differs from that of the normal driver, so we compared it
with Stdlib only after subtracting each driver's control. Finally, we
checked that the results hold when we compare runs only within the
same round, which removes slow changes in the machine over time, and
when we leave out outlying runs.

\textbf{RQ2.} Each round contained one run of every condition, so we
compared conditions within rounds with a paired $t$-test, which needs
only the differences to be roughly normal, Holm-adjusted within each
experiment. We checked the results with a Wilcoxon rank sum test and
without outlying runs. We predicted each saving as the number of
messages per run times the benchmark's per-message saving at
1,000\,messages/s and 64\,bytes, and compared it with the measured
saving.

\section{Results}
\label{sec:results}
This section answers our two research questions: Section~\ref{sec:rq1} compares the libraries in the controlled benchmark (RQ1), and Section~\ref{sec:rq2} tests whether their savings carry over to real applications (RQ2).

\subsection{RQ1: When do logging libraries differ in energy?}
\label{sec:rq1}

\begin{figure*}[t]
\centering
\includegraphics[width=\textwidth]{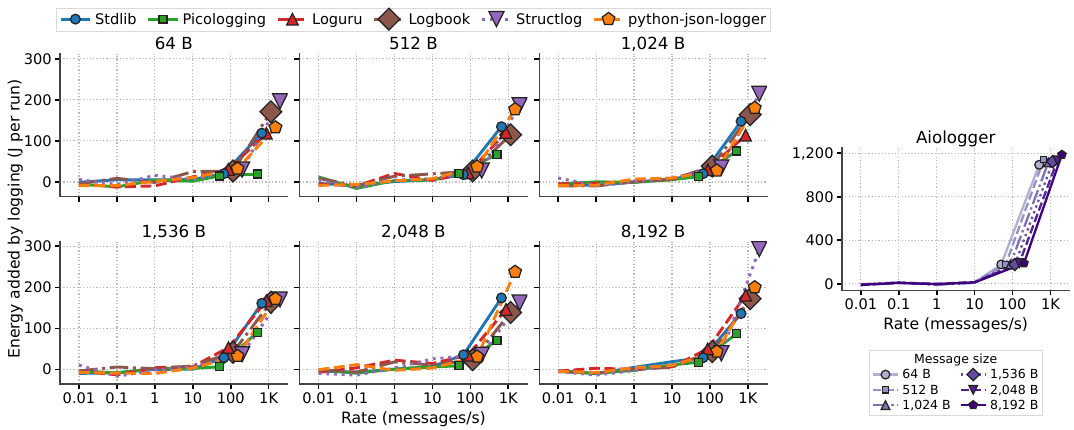}

\caption{Energy added by logging per 120-second run, by logging rate.
Each panel shows one message size; Aiologger has its own scale. Markers show the two highest rates, 100 and 1,000\,messages/s}

\label{fig:rq1}
\end{figure*}

We compare the libraries by the energy they add per message, with Stdlib as the reference. Fig.~\ref{fig:rq1} shows the energy that logging added at every rate and message size, and Table~\ref{tab:perlog} gives the energy per message and the statistical comparison with Stdlib at the two highest rates.

\begin{table*}[t]
\centering
\caption{Energy per message ($\mu$J, mean over six message sizes) and
difference from Stdlib ($\Delta$, with 95\% CI). Bold: $p<0.05$
(Holm-corrected Wilcoxon rank sum test). Supporting earlier observations~\cite{chowdhury2018} related to bundling~\cite{chowdhury2019}, we also observe that energy per message is lower with a higher rate of logging. }
\label{tab:perlog}
\small
\setlength{\tabcolsep}{4pt}
\begin{tabular}{@{}lrrrrrrrr@{}}
\toprule
 & \multicolumn{4}{c}{\textbf{1,000 messages/s}}
 & \multicolumn{4}{c}{\textbf{100 messages/s}} \\
\cmidrule(lr){2-5}\cmidrule(l){6-9}
Library
 & $\mu$J & $\Delta$ [95\% CI] & $\delta$ & $p$
 & $\mu$J & $\Delta$ [95\% CI] & $\delta$ & $p$ \\
\midrule
Picologging
 & 568 & $-643$ [$-820$, $-469$] & $-0.72$ & $\mathbf{<0.001}$
 & 1,108 & $-984$ [$-1{,}481$, $-533$] & $-0.50$ & $\mathbf{<0.001}$ \\
Loguru
 & 1,176 & $-35$ [$-260$, 185] & 0.09 & 1.00
 & 3,041 & 949 [282, 1,678] & 0.31 & 0.07 \\
Stdlib
 & 1,211 & --- & --- & ---
 & 2,092 & --- & --- & --- \\
Logbook
 & 1,284 & 72 [$-123$, 267] & 0.18 & 0.85
 & 2,779 & 687 [24, 1,432] & 0.27 & 0.21 \\
python-json-logger
 & 1,527 & 316 [83, 555] & 0.39 & \textbf{0.006}
 & 2,831 & 738 [163, 1,301] & 0.34 & \textbf{0.044} \\
Structlog
 & 1,702 & 490 [312, 668] & 0.61 & $\mathbf{<0.001}$
 & 2,846 & 754 [279, 1,189] & 0.46 & $\mathbf{<0.001}$ \\
Aiologger
 & 9,436 & 8,225 [7,862, 8,570] & --- & ---
 & 15,092 & 13,000 [12,173, 13,835] & --- & --- \\
\bottomrule
\end{tabular}
\end{table*}

\textbf{Finding 1: Logging used measurable energy only at 100 messages per second or more.}
Up to 10 messages per second, every library stayed close to zero in all panels of Fig.~\ref{fig:rq1}. The added energy was smaller than the normal variation between identical runs: for every library, the upper end of the 95\% confidence interval of the added power was at most 0.18\,W, so the libraries cannot be told apart at these rates. At 100 and 1,000\,messages per second, logging added clearly measurable energy, and the confidence interval of every library's energy per message lay above zero (Table~\ref{tab:perlog}); at 1,000\,messages per second, for example, Stdlib added about 1.2\,W.

\textbf{Finding 2: At high rates, the library mattered: from about half to about eight times the energy of Stdlib.}
Compared with Stdlib, the libraries fell into three groups (Table~\ref{tab:perlog}):
\begin{itemize}
\item \emph{Less energy:} Picologging used about half as much energy per message as Stdlib at both rates, a significant difference with a large effect. It also used significantly less energy than every other library.

\item \emph{No significant difference:} Loguru and Logbook used about as much as Stdlib at 1,000\,messages per second. At 100\,messages per second, both used more on average, but their runs varied widely, so the difference was not significant once the $p$-values were corrected for the many library pairs we tested (Holm).

\item \emph{More energy:} Structlog used about 40\% more than Stdlib, significantly at both rates. python-json-logger used about 26\% more than Stdlib at 1,000\,messages per second, and this difference was significant when we compared all runs. When we compared only runs from the same round, however, it was no longer significant (Section~\ref{sec:stats}), so we cannot be sure that python-json-logger uses more energy than Stdlib. Aiologger, with every call awaited, used about eight times as much as Stdlib.

\end{itemize}
\textbf{Finding 3: Message size mattered less than the logging rate.}
In every panel of Fig.~\ref{fig:rq1}, the energy of logging rose steeply between 10 and 1,000\,messages per second, whatever the message size. Message size had a smaller effect. At 1,000\,messages per second, an 8,192-byte message cost Stdlib only about a tenth more energy than a 64-byte message, because most of the cost of a log call does not depend on its length. Picologging is the exception: its calls are so cheap that the larger message almost doubled their cost. Statistically, energy increased with message size for three libraries at 1,000\,messages per second (Picologging, python-json-logger, and Aiologger; Kendall's $\tau_b$ = 0.32 to 0.38, $p \le 0.016$), and for all except Stdlib after removing outlying runs. At 100\,messages per second, no library showed a significant size effect, except Aiologger in the permutation test.

\rqbox{\textbf{Answer to RQ1.} The libraries differ in energy, but only when a program logs often. When logging is rare, no library adds measurable energy. Picologging is the most energy-efficient library, and Aiologger uses by far the most energy; the other libraries use about as much as the standard library or somewhat more. How often a program logs affects energy more than how long its messages are.}

\subsection{RQ2: Energy Savings in Real-World Applications}
\label{sec:rq2}

\begin{figure}[t]
  \centering
  \includegraphics[width=\columnwidth]{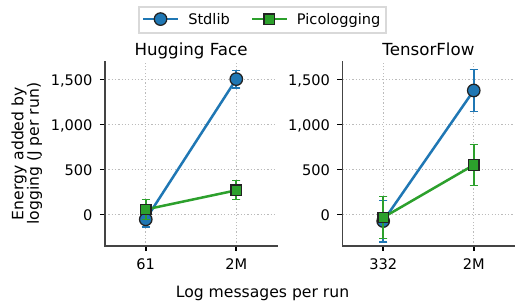}
 \caption{Energy added by logging per training run (mean, 95\% CI). Each point is the run's energy minus the same application with logging off.}
  \label{fig:rq2}
\end{figure}

Table~\ref{tab:rq2} compares the energy of a training run with the
default library (Stdlib) and with the most energy-efficient Picologging, for each application and
amount of logging; Fig.~\ref{fig:rq2} shows how much energy logging
itself added.

\begin{table}[t]
\centering
\caption{Stdlib, Pico: mean energy per training run (kJ). $\Delta$:
Picologging minus Stdlib, in \% of Stdlib, with 95\% CI (negative =
Picologging used less). $p$: paired $t$-test, Holm-corrected. Normal:
the application's own logging; heavy: about two million messages per
run. HF: Hugging Face Transformer; TF: TensorFlow.}
\label{tab:rq2}
\footnotesize
\setlength{\tabcolsep}{2pt}
\begin{tabular}{@{}lrrrr@{}}
\toprule
Workload & Stdlib & Pico & $\Delta$ \% [95\% CI] & $p$ \\
\midrule
HF, normal & 37.03 & 37.14 & $+0.3$ [$+0.1$, $+0.5$] & 0.04 \\
TF, normal, 1/step & 17.59 & 17.63 & $+0.2$ [$-1.0$, $+1.4$] & 1.00 \\
TF, normal, 1/5 steps & 17.67 & 17.39 & $-1.6$ [$-4.8$, $+1.6$] & 1.00 \\
\midrule
HF, heavy & 38.59 & 37.35 & $-3.2$ [$-3.5$, $-2.9$] & $<0.001$ \\
TF, heavy & 19.04 & 18.21 & $-4.3$ [$-4.7$, $-4.0$] & $<0.001$ \\
\bottomrule
\end{tabular}
\end{table}

\textbf{Finding 4: Picologging saved energy only when the applications
logged heavily, and the saving grew with the amount of logging.}
With their normal logging, both applications wrote fewer than one
message per second, and switching to Picologging made no reliable
difference (Table~\ref{tab:rq2}). In TensorFlow, the differences were
not significant. In Hugging Face Transformer, the two sets of runs differed by
0.3\%, but this difference cannot come from the logging library: only
14 messages per run went through Picologging, which cost far less than
1\,J even with Stdlib, so the difference most likely reflects variation
in the training runs themselves.

With heavy logging, about two million messages per run, a training run
used 3.2\% less energy with Picologging in Hugging Face Transformer and
4.3\% less in TensorFlow. Both savings were significant, Picologging used less energy than Stdlib in every one of
the 30 rounds in both applications, and its runs also finished 19\,s
and 29\,s sooner. Consistent with this, logging itself added much less
energy with Picologging than with Stdlib (Fig.~\ref{fig:rq2}).


To check whether the benchmark predicts these savings, we multiplied the two million messages by Picologging’s saving per message in the benchmark. This gives an expected saving of 1,662,J per run, with a 95\% confidence interval of 863 to 2,496,J. The measured saving in Hugging Face Transformer, 1,235,J, was about three quarters of this and lay within the interval; the saving in TensorFlow, 828,J, was about half of it, just below the interval.

\rqbox{\textbf{Answer to RQ2.} Replacing the standard library with Picologging saves energy in real applications when they log heavily. In both applications, Picologging used less energy in every round of the experiment; the saving matched the benchmark’s prediction in Hugging Face Transformer and reached about half of it in TensorFlow.}

\section{Discussion}
\label{sec:discussion}

\textbf{Check how often code logs before choosing a library.}
The choice of library mattered only when a program logged often. In
the benchmark, logging at ten messages per second or less added too
little energy to tell the libraries apart, just as Chowdhury et al.\
found that such logging had little effect on Android
phones~\cite{chowdhury2018}; occasional logging thus seems to cost
little energy on very different platforms. The applications showed
the same pattern: with their normal logging, switching the library
saved nothing we could measure, and a clear saving appeared only when
they logged millions of messages per run, as they may when developers
turn on detailed debug logging~\cite{li2017}. Developers should
therefore look first at logging calls inside loops and frequently
called functions. For most libraries, the cost comes mainly from each
call rather than from the length of its message, so writing fewer
messages saves more than writing shorter ones.

\textbf{How a library is built sets the cost of a log call.}
Picologging implements the standard logging interface in compiled C
rather than in Python~\cite{picologging}, which likely explains why
each message costs less. Aiologger is designed to keep an
\texttt{asyncio} application responsive~\cite{aiologger}, not to save
energy: used as its documentation shows, with every call awaited, each
message passes through the event loop~\cite{pyasyncio}, and it used
by far the most energy. An asynchronous design therefore does not make
logging cheaper. Structlog, which builds each event through a chain of
processors~\cite{structlog}, also cost more, probably because of this
extra work.

\textbf{Popularity does not show energy efficiency.}
Picologging is the least downloaded library we studied, yet it used
the least energy whenever logging was frequent, while Structlog, the
most downloaded, used more than Stdlib. Download counts therefore say
little about energy, which developers cannot see when they choose a
library; library documentation could help by reporting what a logging
call costs. Low popularity may, however, reflect maturity: Picologging
is still a beta release, so developers who switch to a more efficient
library should also check that their application still behaves
correctly.
\section{Threats to Validity}
\label{sec:threats}

\textbf{Construct validity.} We measure the energy of the whole machine, not of the library code alone, and subtracting the control assumes that the costs of the timing loop and of logging add up. The benchmark's energy excludes log data that the operating system writes to disk after the workload; including it changed the energy per message by at most about 2\%. Application savings are conservative, because the idle energy saved when Picologging runs finish sooner is not counted.

\textbf{Internal validity.} Background activity and slow drift cannot be removed completely; stability checks, per-run idle baselines, randomized rounds, and the quality rules reduce them. Some runs showed small power steps that we could not explain, but they occurred under all libraries, and excluding outlying runs did not change the comparisons. Because Aiologger's calls often started late, its runs slept less often than its control, so its cost is, if anything, underestimated.

\textbf{External validity.} We tested seven library versions on one
desktop machine with local NVMe storage, writing minimally
formatted messages to a file at the DEBUG level; other
hardware, richer formats, console output, rotation, and remote
logging may change the results. The applications are two CPU-based machine-learning workloads, one with an instrumented
heavy-logging configuration, and only part of Hugging Face Transformer’s
normal logging was replaced

\textbf{Conclusion validity.} We report effect sizes and confidence
intervals alongside Holm-corrected tests and checked the
benchmark with block-aware tests. The application experiments have 30 runs per condition, so small application-level savings may not be detected.

\section{Conclusion}
\label{sec:conclusion}

This paper examined whether the choice of logging library affects the
energy consumption of Python programs. We measured seven libraries in
a controlled benchmark and then tested the most efficient one in
Hugging Face Transformers and TensorFlow training.

Logging frequency turned out to be the deciding factor. Occasional
logging cost too little energy to separate the libraries, but at high
logging rates their costs diverged widely, from Picologging, the
cheapest, to the asynchronous Aiologger, the most expensive, while the
length of a message played a smaller role (RQ1). The benchmark's
ranking also held in practice: under heavy logging, Picologging
consistently lowered the energy of model training in both frameworks,
in line with the benchmark's estimate for Hugging Face and at about
half of it for TensorFlow (RQ2).

Developers can therefore reduce the energy of logging-intensive code
by switching to a more efficient library, without changing what their
programs log, and by combining information into fewer messages. Future
work will identify which steps of the logging pipeline, creating,
formatting, or writing a message, consume the energy, and will extend
the study to other hardware and to server workloads.

\section{Acknowledgement}
\label{sec:acknowledgement}
This research was partially supported by an NSERC Discovery Grant.

\bibliographystyle{IEEEtran}
\bibliography{references}

@misc{iea2026,
  author       = {{International Energy Agency}},
  title        = {Key Questions on Energy and {AI}},
  year         = {2026},
  howpublished = {\url{https://www.iea.org/reports/key-questions-on-energy-and-ai}}
}

@misc{patterson2021,
  author       = {David Patterson and others},
  title        = {Carbon emissions and large neural network training},
  howpublished = {arXiv:2104.10350},
  year         = {2021}
}

@article{oliveira2021collections,
  author  = {Wellington Oliveira and Renato Oliveira and Fernando Castor and Gustavo Pinto and Jo{\~a}o Paulo Fernandes},
  title   = {Improving energy-efficiency by recommending {Java} collections},
  journal = {Empirical Softw. Eng.},
  volume  = {26},
  number  = {3},
  year    = {2021}
}

@article{zeng2019,
  author  = {Yi Zeng and Jinfu Chen and Weiyi Shang and Tse-Hsun Chen},
  title   = {Studying the characteristics of logging practices in mobile apps: a case study on {F-Droid}},
  journal = {Empirical Softw. Eng.},
  volume  = {24},
  number  = {6},
  year    = {2019}
}

@misc{pylogging,
  author       = {{Python Software Foundation}},
  title        = {Logging HOWTO,},
  howpublished = {\url{https://docs.python.org/3/howto/logging.html}}
}

@article{chowdhury2018,
  author  = {Shaiful Chowdhury and Silvia {Di Nardo} and Abram Hindle and Zhen Ming Jiang},
  title   = {An exploratory study on assessing the energy impact of logging on {Android} applications},
  journal = {Empirical Softw. Eng.},
  volume  = {23},
  number  = {3},
  year    = {2018}
}

@misc{github2025,
  author       = {{GitHub}},
  title        = {Octoverse 2025},
  year         = {2025},
  howpublished = {\url{https://github.blog/news-insights/octoverse/}}
}

@article{foalem2024,
  author  = {Patrick Loic Foalem and Foutse Khomh and Heng Li},
  title   = {Studying logging practice in machine learning-based applications},
  journal = {Inf. Softw. Technol.},
  volume  = {170},
  year    = {2024}
}

@article{chen2021,
  author  = {Boyuan Chen and Zhen Ming Jiang},
  title   = {A survey of software log instrumentation},
  journal = {ACM Comput. Surv.},
  volume  = {54},
  number  = {4},
  year    = {2021}
}

@inproceedings{yuan2012,
  author    = {Ding Yuan and Soyeon Park and Yuanyuan Zhou},
  title     = {Characterizing logging practices in open-source software},
  booktitle = {Proc. ICSE},
  year      = {2012}
}

@article{chen2017,
  author  = {Boyuan Chen and Zhen Ming Jiang},
  title   = {Characterizing logging practices in {Java}-based open source software projects -- a replication study in {Apache Software Foundation}},
  journal = {Empirical Softw. Eng.},
  volume  = {22},
  number  = {1},
  year    = {2017}
}

@inproceedings{alves2021,
  author    = {Marco Alves and Hugo Paula},
  title     = {Identifying logging practices in open source {Python} containerized application projects},
  booktitle = {Proc. SBES},
  year      = {2021}
}

@inproceedings{he2016,
  author    = {Shilin He and Jieming Zhu and Pinjia He and Michael R. Lyu},
  title     = {Experience report: System log analysis for anomaly detection},
  booktitle = {Proc. ISSRE},
  year      = {2016}
}

@article{he2021,
  author  = {Shilin He and Pinjia He and Zhuangbin Chen and Tianyi Yang and Yuxin Su and Michael R. Lyu},
  title   = {A survey on automated log analysis for reliability engineering},
  journal = {ACM Comput. Surv.},
  volume  = {54},
  number  = {6},
  year    = {2021}
}

@article{li2021,
  author  = {Heng Li and Weiyi Shang and Bram Adams and Mohammed Sayagh and Ahmed E. Hassan},
  title   = {A qualitative study of the benefits and costs of logging from developers' perspectives},
  journal = {IEEE Trans. Softw. Eng.},
  volume  = {47},
  number  = {12},
  year    = {2021}
}

@inproceedings{ding2015,
  author    = {Rui Ding and others},
  title     = {{Log2}: A cost-aware logging mechanism for performance diagnosis},
  booktitle = {Proc. USENIX ATC},
  year      = {2015}
}

@inproceedings{zhao2017,
  author    = {Xu Zhao and Kirk Rodrigues and Yu Luo and Michael Stumm and Ding Yuan and Yuanyuan Zhou},
  title     = {{Log20}: Fully automated optimal placement of log printing statements under specified overhead threshold},
  booktitle = {Proc. SOSP},
  year      = {2017}
}

@article{pereira2021,
  author  = {Rui Pereira and others},
  title   = {Ranking programming languages by energy efficiency},
  journal = {Sci. Comput. Program.},
  volume  = {205},
  year    = {2021}
}

@inproceedings{kabinna2016,
  author    = {Suhas Kabinna and Cor-Paul Bezemer and Weiyi Shang and Ahmed E. Hassan},
  title     = {Logging library migrations: a case study for the {Apache Software Foundation} projects},
  booktitle = {Proc. MSR},
  year      = {2016}
}

@misc{picologging,
  author       = {{Microsoft}},
  title        = {Picologging},
  howpublished = {\url{https://github.com/microsoft/picologging}}
}

@misc{structlog,
  author       = {Hynek Schlawack},
  title        = {structlog},
  howpublished = {\url{https://www.structlog.org}}
}

@misc{aiologger,
  author       = {Diogo Magalh{\~a}es Martins},
  title        = {aiologger},
  howpublished = {\url{https://github.com/async-worker/aiologger}}
}

@article{cruz2019,
  author  = {Luis Cruz and Rui Abreu},
  title   = {Catalog of energy patterns for mobile applications},
  journal = {Empirical Softw. Eng.},
  volume  = {24},
  number  = {4},
  year    = {2019}
}

@inproceedings{hasan2016,
  author    = {Samir Hasan and Zachary King and Munawar Hafiz and Mohammed Sayagh and Bram Adams and Abram Hindle},
  title     = {Energy profiles of {Java} collections classes},
  booktitle = {Proc. ICSE},
  year      = {2016}
}

@inproceedings{chowdhury2019,
  author    = {Shaiful Alam Chowdhury and Abram Hindle and Rick Kazman and Takumi Shuto and Ken Matsui and Yasutaka Kamei},
  title     = {{GreenBundle}: An empirical study on the energy impact of bundled processing},
  booktitle = {Proc. ICSE},
  year      = {2019}
}

@inproceedings{nahrstedt2024,
  author    = {Felix Nahrstedt and Mehdi Karmouche and Karolina Bargie{\l} and Pouyeh Banijamali and Apoorva Nalini Pradeep Kumar and Ivano Malavolta},
  title     = {An empirical study on the energy usage and performance of {Pandas} and {Polars} data analysis {Python} libraries},
  booktitle = {Proc. EASE},
  year      = {2024}
}

@inproceedings{chowdhury2016,
  author    = {Shaiful Alam Chowdhury and Varun Sapra and Abram Hindle},
  title     = {Client-side energy efficiency of {HTTP/2} for web and mobile app developers},
  booktitle = {Proc. SANER},
  year      = {2016}
}

@inproceedings{kumar2026,
  author    = {Punit Kumar and Asif Imran and Tevfik Kosar},
  title     = {Energy consumption of dataframe libraries for end-to-end deep learning pipelines -- a comparative analysis},
  booktitle = {Proc. GREENS},
  year      = {2026}
}

@misc{highlight2023,
  author       = {Vadim Korolik},
  title        = {The 5 best logging libraries for {Python}},
  year         = {2023},
  howpublished = {\url{https://highlight.io/blog/5-best-python-logging-libraries}}
}

@misc{betterstack2026,
  author       = {Ayooluwa Isaiah},
  title        = {Logging in {Python}: A comparison of the top 6 libraries},
  year         = {2026},
  howpublished = {\url{https://betterstack.com/community/guides/logging/best-python-logging-libraries}}
}

@misc{dash02026,
  author       = {Ayooluwa Isaiah},
  title        = {Choosing a {Python} logging library in 2026},
  year         = {2026},
  howpublished = {\url{https://www.dash0.com/guides/python-logging-libraries}}
}

@misc{pyasyncio,
  author       = {{Python Software Foundation}},
  title        = {asyncio --- Asynchronous {I/O}},
  howpublished = {\url{https://docs.python.org/3.10/library/asyncio.html}}
}

@misc{gholamian2021,
  author       = {Sina Gholamian and Paul A. S. Ward},
  title        = {A comprehensive survey of logging in software: From logging statements automation to log mining and analysis},
  howpublished = {arXiv:2110.12489},
  year         = {2021}
}

@inproceedings{nagaraj2012,
  author    = {Karthik Nagaraj and Charles Killian and Jennifer Neville},
  title     = {Structured comparative analysis of systems logs to diagnose performance problems},
  booktitle = {Proc. NSDI},
  year      = {2012}
}

@inproceedings{syer2013,
  author    = {Mark D. Syer and Zhen Ming Jiang and Meiyappan Nagappan and Ahmed E. Hassan and Mohamed Nasser and Parminder Flora},
  title     = {Leveraging performance counters and execution logs to diagnose memory-related performance issues},
  booktitle = {Proc. ICSM},
  year      = {2013}
}

@article{li2017,
  author  = {Heng Li and Weiyi Shang and Ahmed E. Hassan},
  title   = {Which log level should developers choose for a new logging statement?},
  journal = {Empirical Softw. Eng.},
  volume  = {22},
  number  = {4},
  year    = {2017}
}

@misc{courty2024,
  author       = {Beno{\^i}t Courty and others},
  title        = {{CodeCarbon}},
  year         = {2024},
  howpublished = {\url{https://github.com/mlco2/codecarbon}}
}

@misc{quarchpam,
  author       = {{Quarch Technology}},
  title        = {{AC} power analysis modules: Datasheet},
  year         = {2022},
  howpublished = {\url{https://quarch.com/wp-content/uploads/2022/12/AC-Power-Analysis-Modules.pdf}}
}

@book{wohlin2012,
  author    = {Claes Wohlin and Per Runeson and Martin H{\"o}st and Magnus C. Ohlsson and Bj{\"o}rn Regnell and Anders Wessl{\'e}n},
  title     = {Experimentation in Software Engineering},
  publisher = {Springer},
  year      = {2012}
}

@misc{cruz2021guide,
  author       = {Lu{\'i}s Cruz},
  title        = {Green software engineering done right: A scientific guide to set up energy efficiency experiments},
  year         = {2021},
  howpublished = {\url{https://luiscruz.github.io/2021/10/10/scientific-guide.html}}
}

@inproceedings{barbaroque2024,
  author    = {Enrique {Barba Roque} and Lu{\'i}s Cruz and Thomas Durieux},
  title     = {Unveiling the energy vampires: A methodology for debugging software energy consumption},
  booktitle = {Proc. ICSE},
  year      = {2025}
}

@inproceedings{wolf2020,
  author    = {Thomas Wolf and others},
  title     = {Transformers: State-of-the-art natural language processing},
  booktitle = {Proc. EMNLP: System Demonstrations},
  year      = {2020}
}

@inproceedings{abadi2016,
  author    = {Mart{\'i}n Abadi and others},
  title     = {{TensorFlow}: A system for large-scale machine learning},
  booktitle = {Proc. OSDI},
  year      = {2016}
}

@misc{sanh2019,
  author       = {Victor Sanh and Lysandre Debut and Julien Chaumond and Thomas Wolf},
  title        = {{DistilBERT}, a distilled version of {BERT}: smaller, faster, cheaper and lighter},
  howpublished = {arXiv:1910.01108},
  year         = {2019}
}

@inproceedings{wang2018,
  author    = {Alex Wang and Amanpreet Singh and Julian Michael and Felix Hill and Omer Levy and Samuel R. Bowman},
  title     = {{GLUE}: A multi-task benchmark and analysis platform for natural language understanding},
  booktitle = {Proc. BlackboxNLP Workshop at EMNLP},
  year      = {2018}
}

@inproceedings{resnet2016,
  author    = {Kaiming He and Xiangyu Zhang and Shaoqing Ren and Jian Sun},
  title     = {Deep residual learning for image recognition},
  booktitle = {Proc. CVPR},
  year      = {2016}
}

@techreport{cifar2009,
  author      = {Alex Krizhevsky},
  title       = {Learning multiple layers of features from tiny images},
  institution = {Univ. of Toronto},
  year        = {2009}
}

@misc{tfmodelgarden,
  author       = {{TensorFlow}},
  title        = {{TensorFlow Model Garden}},
  howpublished = {\url{https://github.com/tensorflow/models}}
}

@inproceedings{romano2006,
  author    = {Jeanine Romano and Jeffrey D. Kromrey and Jesse Coraggio and Jeff Skowronek},
  title     = {Appropriate statistics for ordinal level data: Should we really be using t-test and {Cohen's d} for evaluating group differences on the {NSSE} and other surveys?},
  booktitle = {Annual Meeting of the Florida Association of Institutional Research},
  year      = {2006}
}

\end{document}